\pdfoutput=1
\documentclass[aps,prx,nofootinbib,longbibliography]{revtex4-2}
\usepackage{hyperref}

\usepackage{amsmath, amsfonts, amscd, amsthm, xspace, mdframed}
\usepackage{mathtools, amssymb}              
\usepackage{dsfont, mathrsfs, nicefrac, stmaryrd, bm, bbm, 
}
\usepackage{enumitem}

\usepackage{graphicx, graphics, color}
\hypersetup{bookmarksopen=false, breaklinks=false, pdfborder={0 0 0},%
    colorlinks=true}
\usepackage{tikz-cd}
\usepackage{changepage}
\usepackage{iftex}

\ifXeTeX%
  \usepackage{fontspec}
  \usepackage{unicode-math}           
  
\else
  \ifLuaTeX%
    \usepackage{fontspec}
    \usepackage{unicode-math} 
    
  \else
    \usepackage[T1]{fontenc}
    \usepackage{lmodern}
  \fi
\fi

\usepackage{savesym}
\savesymbol{degree}
\savesymbol{corresponds}
\restoresymbol{whatever}{degree}
\restoresymbol{whatever2}{corresponds}

\usepackage{tikz}
\usetikzlibrary{arrows, chains, matrix, positioning, scopes}
\usepackage[most]{tcolorbox}

\theoremstyle{definition}

\tcbuselibrary{breakable,skins}
\newtcolorbox{thmbox}[1][]{enhanced, breakable, sharp corners,
  boxrule=0pt, frame hidden, colback=black!4.5,
  borderline west={0.7pt}{0pt}{black!50},
  left=7pt, right=7pt, top=5pt, bottom=5pt,
  before skip=8pt, after skip=8pt, #1}
\newtcolorbox{defbox}[1][]{enhanced, breakable, sharp corners,
  boxrule=0pt, frame hidden, colback=black!4.5,
  borderline west={0.6pt}{0pt}{black!40},
  left=7pt, right=7pt, top=5pt, bottom=5pt,
  before skip=8pt, after skip=8pt, #1}
\newcommand{\NewBoxedEnv}[3][thmbox]{
  \NewDocumentEnvironment{#2}{o}
    {\begin{#1}\IfNoValueTF{##1}{\begin{#3}}{\begin{#3}[##1]}}
    {\end{#3}\end{#1}}}
\NewBoxedEnv{theoremBoxed}{theorem}
\NewBoxedEnv{lemmaBoxed}{lemma}
\NewBoxedEnv{corollaryBoxed}{corollary}
\NewBoxedEnv{propositionBoxed}{proposition}
\NewBoxedEnv[defbox]{definitionBoxed}{definition}

\usepackage{thmtools}
\usepackage{thm-restate}

\DeclarePairedDelimiterX{\pa}[1]{(}{)}{#1} 
\DeclarePairedDelimiterX{\pb}[1]{[}{]}{#1} 
\DeclarePairedDelimiterX{\pc}[1]{\{}{\}}{#1}
\DeclarePairedDelimiterX{\braket}[1]{\langle}{\rangle}{#1}
\DeclarePairedDelimiterX{\verts}[1]{\lvert}{\rvert}{#1}
\DeclarePairedDelimiterX{\Verts}[1]{\lVert}{\rVert}{#1}

\def\8{\infty}

    \def\0{\mathbf{0}}
\def\1{\mathbf{1}}

\DeclareMathOperator{\tr}{Tr}

\DeclareMathOperator{\supp}{supp}

\renewcommand{\ge}{\geqslant}  \renewcommand{\le}{\leqslant}
  
\renewcommand{\qedsymbol}{\nobreak\ifvmode\relax\else
  \ifdim\lastskip<1.5em \hskip-\lastskip\relax\hskip1.5em plus0em minus0.5em\fi
  \nobreak\vrule height0.75em width0.5em depth0.25em\fi}

\newcommand{\scriptveryshortarrow}[1][3pt]{{%
  \hbox{\rule[\scriptratio\dimexpr\fontdimen22\textfont2-.2pt\relax]
    {\scriptratio\dimexpr#1\relax}{\scriptratio\dimexpr.4pt\relax}}%
  \mkern-4mu\hbox{\let\f@size\sf@size\usefont{U}{lasy}{m}{n}\symbol{41}}}}

\newcommand{\explain}[1]{{\color{red}\text{#1}\rightarrow}}

\begin{document}

\title{A half-page proof of Frenkel's integral formula}

\author{Goni Yoeli}
\author{Gilad Gour}
\affiliation{Faculty of Mathematics, Helen Diller Quantum Center, Technion--Israel Institute of Technology, Haifa 3200003, Israel}

\begin{abstract}
We give an elementary, half-page proof of Frenkel's integral formula,
which connects quantum relative entropy to the task of distinguishing two
quantum states. The proof combines Frenkel's common-shift calculation,
eigenvalue counting via Sylvester's law of inertia, and an interchange
of integrals. The same approach gives a direct proof of the operator
layer-cake theorem and a common-shift representation of the
Hirche--Tomamichel \(f\)-divergences.
\end{abstract}

\maketitle

\section{Introduction}\label{sec:introduction}

Frenkel's integral formula connects the operator logarithms that define
quantum relative entropy to the spectral quantities that govern binary
quantum hypothesis testing. For quantum states, it expresses the relative
entropy as a weighted integral of hockey-stick divergences. To state the
formula more generally, let \(\rho\) and \(\sigma\) be positive semidefinite
operators on a finite-dimensional Hilbert space. Their relative entropy
(with natural logarithms) is
\begin{equation}\label{eq:definitions}
D(\rho\|\sigma)\coloneqq\tr[\rho(\log\rho-\log\sigma)]\,,
\end{equation}
when \(\supp(\rho)\subseteq\supp(\sigma)\) and \(+\infty\) otherwise. The hockey-stick
divergences are defined for every \(\gamma\ge 0\) as
\begin{equation}\label{eq:hockey-definition}
E_\gamma(\rho\|\sigma)\coloneqq\tr(\rho-\gamma\sigma)_+\,,
\end{equation}
where \(X_+\) denotes the positive
part of a Hermitian operator \(X\); for a real number \(x\), \(x_+\coloneqq\max\{x,0\}\).
Frenkel stated the formula through the negative parts of the affine
combinations \((1-t)\rho+t\sigma\), \(t\in\mathbb R\) \cite{fre2023},
and Hirche and Tomamichel \cite[Corollary~2.3]{ht2024} rewrote it in
the following form.

\begin{theoremBoxed}[Frenkel's integral formula \cite{fre2023}]\label{thm-frenkel}
For positive semidefinite operators \(\rho\) and \(\sigma\),
\begin{equation}\label{eq:frenkel-hockey}
D(\rho\|\sigma)-\tr[\rho-\sigma]
=\int_1^\infty
\left(\frac{E_\gamma(\rho\|\sigma)}{\gamma}
     +\frac{E_\gamma(\sigma\|\rho)}{\gamma^2}\right)d\gamma.
\end{equation}
\end{theoremBoxed}

The formula has quickly become a standard tool in quantum information theory.
Frenkel used it to prove the Holevo bound and data processing
under positive trace-preserving maps \cite{fre2023}. Subsequent work applied it to
channel sufficiency and recovery \cite{jen2024,gc2025,lw2026} and to the
construction of quantum R\'enyi and \(f\)-divergences \cite{ht2024}, with
applications to contraction under quantum channels \cite{bgsw2025,if2025}
and the quantum Chernoff bound \cite{bht2025}. The formula also yields
continuity bounds for entropy \cite{blt2025} and underlies semidefinite
bounds for state and channel relative entropy \cite{ks2026,kw2026} as well as
security bounds in device-independent cryptography \cite{ks2024,kslc2026}.

Related work gives an integral representation of entropy in infinite
dimensions \cite{ykhl2025}, expresses relative entropy through a variant
of smooth max-relative entropy \cite{rld2026}, and characterizes it by
catalytic Lorenz monotonicity \cite{gour2026}. The formula itself admits operator-valued \cite{fri2026a}
and infinite-dimensional extensions \cite{jen2024}, including versions
for von Neumann algebras \cite{lw2026,hmt2026,kslc2026,sfls2026}.
Schmitt \cite{sch2026} derived it using tracial joint spectral measures
\cite{hei2025}. A further connection is with Cheng and Liu's operator
layer-cake theorem, which gives the optimal error exponent for
classical--quantum channel coding above the critical rate \cite{cl2025}
and sharper one-shot bounds for quantum covering problems \cite{cgh+2025}.
The layer-cake theorem implies Frenkel's formula \cite{lhc2025}, and the
converse also holds \cite{cgll2025}.

Given the range of uses, it is natural to ask whether
the formula has a short proof based directly on the positive-part traces in
Eq.~\eqref{eq:frenkel-hockey}.
Frenkel's original proof shifts both operators by the same multiple of the identity
and integrates the derivative of the relative entropy along this shift.
He obtains the negative-part expression equivalent to the hockey-stick
integral by integrating by parts in the
shift parameter \(r\) and expressing the new integrand in terms of residues
of the logarithmic derivative of \(\det((1-t)\rho+t\sigma+rI)\).
Contour integration relates these residues to the zero set of the determinant,
and perturbation and continuity handle multiple eigenvalues.
The argument thus leaves the spectral quantities
of the statement for complex analysis and the geometry of an algebraic
curve.

Below we carry out the same common-shift reduction and evaluate the
hockey-stick integral directly, by counting eigenvalues via Sylvester's law of inertia.
Combined with Frenkel's argument \cite{fre2023}, this also gives a short
route to data processing for quantum relative entropy
and hence to strong subadditivity of von Neumann entropy.
Changing the weights \(1/\gamma\) and \(1/\gamma^2\) leads to a common-shift
representation of the Hirche--Tomamichel \(f\)-divergences
(Sec.~\ref{sec:common-shift}). The same counting principle
(Sec.~\ref{sec:counting}) yields the operator
layer-cake theorem (Sec.~\ref{sec:operator}).

\section{A short proof by counting eigenvalues}\label{sec:frenkel}

\begin{proof}[Proof of Theorem~\ref{thm-frenkel}]
\relpenalty=10000
\binoppenalty=10000
\setlength{\abovedisplayskip}{6pt}
\setlength{\belowdisplayskip}{6pt}
\setlength{\abovedisplayshortskip}{6pt}
\setlength{\belowdisplayshortskip}{6pt}
We may assume \(\supp(\rho)\subseteq\supp(\sigma)\). Otherwise, let \(P\) be the projection
onto \(\ker\sigma\). For all \(\gamma\ge1\) we have
\(E_\gamma(\rho\|\sigma)\ge\tr[P(\rho-\gamma\sigma)]=\tr[P\rho]>0\),
so both sides of Eq.~\eqref{eq:frenkel-hockey} are infinite. Following Frenkel, set
\[
\rho_r\coloneqq\rho+rI,\qquad \sigma_r\coloneqq\sigma+rI,\qquad
\Delta_r\coloneqq\sigma_r^{-1/2}\rho_r\sigma_r^{-1/2},\qquad
g(r)\coloneqq D(\rho_r\|\sigma_r),\qquad r>0.
\]
Continuity of \(x\log x\) and diagonalization of \(\sigma\) show
\(g(0^+)=D(\rho\|\sigma)\), and \(\log(I+X/r)=X/r+O(r^{-2})\) shows
\(g(\infty)=\tr[\rho-\sigma]\). So
\(D(\rho\|\sigma)-\tr[\rho-\sigma]=\int_0^\infty -g'(r)\,dr\).
The integrand is
\(-g'(r)=\tr[\rho_r\sigma_r^{-1}-I-\log\rho_r+\log\sigma_r]\).
By cyclicity, \(\tr[\rho_r\sigma_r^{-1}]=\tr[\Delta_r]\). For the logarithms,
\(\tr[\log\rho_r-\log\sigma_r]=\log(\det\rho_r/\det\sigma_r)
=\log\det\Delta_r=\tr\log\Delta_r\). Thus,
\(-g'(r)=\tr[\Delta_r-I-\log\Delta_r]\ge 0\), and
\begin{equation}
D(\rho\|\sigma)-\tr[\rho-\sigma]
=\int_0^\infty\tr[\Delta_r-I-\log\Delta_r]\,dr.
\label{eq:entropy-lambda}
\end{equation}
Applying \(x_+=\int_0^\infty\{x>u\}\,du\) to each eigenvalue of \(X\) yields
\(\tr[X_+]=\int_0^\infty\tr\{X>uI\}\,du\), where \(\{X>Y\}\) is the
projection onto the positive spectral subspace of \(X-Y\)
(an indicator for scalars). For \(\gamma>1\), with \(u=(\gamma-1)r\),
\[
E_\gamma(\rho\|\sigma)=(\gamma-1)
\int_0^\infty\tr\{\rho_r-\gamma\sigma_r>0\}\,dr,
\qquad
E_\gamma(\sigma\|\rho)=(\gamma-1)
\int_0^\infty\tr\{\sigma_r-\gamma\rho_r>0\}\,dr.
\]
Congruence by \(\sigma_r^{-1/2}\) takes \(\rho_r-\gamma\sigma_r\) and
\(\sigma_r-\gamma\rho_r\) to \(\Delta_r-\gamma I\) and \(I-\gamma\Delta_r\).
By Sylvester's law of inertia, invertible congruence preserves the
number \(\tr\{X>0\}\) of positive eigenvalues of a Hermitian \(X\). Hence
\begin{equation}\label{eq:hockey-counts}
E_\gamma(\rho\|\sigma)=(\gamma-1)\int_0^\infty\tr\{\Delta_r>\gamma I\}\,dr,
\qquad
E_\gamma(\sigma\|\rho)=(\gamma-1)\int_0^\infty\tr\{I>\gamma\Delta_r\}\,dr.
\end{equation}
Substituting Eq.~\eqref{eq:hockey-counts} into the right-hand side of
Eq.~\eqref{eq:frenkel-hockey} and exchanging the integrals (Tonelli's theorem;
the integrands are nonnegative) yields \(\int_0^\infty\tr[h(\Delta_r)]\,dr\),
where, for \(x>0\),
\[
h(x)\coloneqq\int_1^\infty(1-\gamma^{-1})
\bigl[\{x>\gamma\}+\gamma^{-1}\{1>\gamma x\}\bigr]\,d\gamma
=x-1-\log x.
\]
Comparing with Eq.~\eqref{eq:entropy-lambda} proves the formula.
\end{proof}

\noindent\textit{Remark.}
Frenkel's common-shift reduction \cite{fre2023} gives
Eq.~\eqref{eq:entropy-lambda}. The eigenvalue-counting step after that equation is new.

\section{A common-shift corollary}\label{sec:common-shift}

Changing the scalar weights applied to the counting identities
in Eq.~\eqref{eq:hockey-counts} gives an integral representation of the
Hirche--Tomamichel \(f\)-divergences.
For convex \(f\in C^2(0,\infty)\) with \(f(1)=0\), define the
Hirche--Tomamichel divergence \cite{ht2024} by
\begin{equation}
D_f(\rho\|\sigma)\coloneqq\tr[\rho-\sigma]+\int_1^\infty
\left(
 f''(\gamma)E_\gamma(\rho\|\sigma)
 +\gamma^{-3}f''(\gamma^{-1})E_\gamma(\sigma\|\rho)
\right)d\gamma.\label{eq:g-hockey}
\end{equation}
For density operators, this is their quantum \(f\)-divergence, based on
the classical integral representation of \(f\)-divergences through
\(E_\gamma\) \cite{sv2016}, building on earlier representations
including \cite{lv2006}.

\begin{corollaryBoxed}[Common-shift representation]\label{cor-g-common-shift}
For \(\rho,\sigma\ge0\) and \(\Delta_r=\sigma_r^{-1/2}\rho_r\sigma_r^{-1/2}\),
\begin{equation}
\begin{gathered}
D_f(\rho\|\sigma)
=\tr[\rho-\sigma]+\int_0^\infty\tr[h_f(\Delta_r)]\,dr,\\
h_f(x)\coloneqq(x-1)f'(x)-f(x)
\end{gathered}\label{eq:g-common-shift}
\end{equation}
including when both sides are infinite.
\end{corollaryBoxed}

\begin{proof}
Substitute the identities in Eq.~\eqref{eq:hockey-counts}
into Eq.~\eqref{eq:g-hockey} and use Tonelli's theorem.
For an eigenvalue \(x\ge1\) of \(\Delta_r\), the scalar integral is
\(\int_1^x(t-1)f''(t)\,dt\); for \(x<1\), the substitution
\(t=\gamma^{-1}\) gives \(\int_x^1(1-t)f''(t)\,dt\).
Both equal \(h_f(x)\ge0\).
Summing over eigenvalues proves the formula.
\end{proof}

The choice \(f(x)=x\log x\) gives \(h_f=h\), the kernel in the
proof of Theorem~\ref{thm-frenkel}, and Eq.~\eqref{eq:g-common-shift}
then gives \(D_f(\rho\|\sigma)=D(\rho\|\sigma)\) by Eq.~\eqref{eq:entropy-lambda}.
This complements the one-sided-shift representation of
\cite[Proposition~4.7]{lhc2025}.

\section{The underlying counting principle}\label{sec:counting}

The two identities in Eq.~\eqref{eq:hockey-counts}
are instances of a single statement. The scalar layer-cake formula writes a
positive-part trace as an integral of eigenvalue counts, and Sylvester's
law of inertia moves these counts to a single operator.
The following proposition states it for general operators.

\begin{propositionBoxed}[Spectral transfer]\label{prop-counting}
Let \(H=H^\dagger\), \(\Lambda\ge0\), and
\(\Lambda_r\coloneqq\Lambda+rI\) for \(r>0\).
For every \(t>0\),
\begin{equation}
\tr[(H-t\Lambda)_+]
=t\int_0^\infty
\tr\{\Lambda_r^{-1/2}H\Lambda_r^{-1/2}>tI\}\,dr.\label{eq:basic-spectral-transfer}
\end{equation}
\end{propositionBoxed}

\begin{proof}
As in the proof of Theorem~\ref{thm-frenkel},
the scalar layer-cake formula and the substitution \(u=tr\) give
\begin{equation}
\begin{aligned}
\tr[(H-t\Lambda)_+]
&=\int_0^\infty\tr\{H-t\Lambda>uI\}\,du\\
&=t\int_0^\infty\tr\{H-t\Lambda_r>0\}\,dr.
\end{aligned}\label{eq:layer-cake}
\end{equation}
By Sylvester's law of inertia,
\begin{equation}
H-t\Lambda_r
=\Lambda_r^{1/2}
(\Lambda_r^{-1/2}H\Lambda_r^{-1/2}-tI)
\Lambda_r^{1/2}
\end{equation}
has as many positive eigenvalues as
\(\Lambda_r^{-1/2}H\Lambda_r^{-1/2}-tI\), which proves
Eq.~\eqref{eq:basic-spectral-transfer}.
\end{proof}

The equality
\(\tr\{H-t\Lambda_r>0\}=\tr\{\Lambda_r^{-1/2}H\Lambda_r^{-1/2}>tI\}\)
is the finite-dimensional Birman--Schwinger principle \cite{flw2022}, here for Hermitian \(H\).

With \(H=\rho-\sigma\), \(\Lambda=\sigma\) and \(t=\gamma-1\),
Eq.~\eqref{eq:basic-spectral-transfer} reduces to the first
identity in Eq.~\eqref{eq:hockey-counts}, since
\(\sigma_r^{-1/2}(\rho-\sigma)\sigma_r^{-1/2}=\Delta_r-I\).
For \(\gamma>1\), taking \(H=\sigma-\rho\), \(\Lambda=\sigma\), and
\(t=1-\gamma^{-1}\) in Eq.~\eqref{eq:basic-spectral-transfer} and multiplying
both sides by \(\gamma\) gives the second identity in Eq.~\eqref{eq:hockey-counts}.
With \(H=\rho\), \(\Lambda=\sigma\) and \(t=\gamma>0\), it gives the
one-sided-shift representation
\begin{equation*}
E_\gamma(\rho\|\sigma)
=\gamma\int_0^\infty\tr\{\sigma_r^{-1/2}\rho\,\sigma_r^{-1/2}>\gamma I\}\,dr;
\end{equation*}
related representations appear in~\cite{lhc2025}.

\section{Operator layer cake}\label{sec:operator}

Proposition~\ref{prop-counting} also gives the operator layer-cake identity of
Cheng and Liu \cite{cl2025}.

\begin{theoremBoxed}[Operator layer cake]\label{thm-olc}
For \(\Lambda>0\) and \(H=H^\dagger\),
\begin{equation}
\left.\frac{d}{d\epsilon}\log(\Lambda+\epsilon H)\right|_{\epsilon=0}
=\int_0^\infty
\big(\{H>s\Lambda\}-\{-H>s\Lambda\}\big)\,ds.\label{eq:olc}
\end{equation}
\end{theoremBoxed}

\begin{proof}
The projections \(\{\pm H>s\Lambda\}\) vanish for
\(s>\|H\|/\lambda_{\min}(\Lambda)\), so the integral in
Eq.~\eqref{eq:olc} is well defined. Both sides of Eq.~\eqref{eq:olc}
are Hermitian, so it suffices to show that their traces
against every Hermitian \(Y\) agree. Fix such a \(Y\). We show that
\(\int_0^\infty\tr[Y(\{H>s\Lambda\}-\{-H>s\Lambda\})]\,ds\) and
\(\tr\big[Y\left.\frac{d}{d\epsilon}\log(\Lambda+\epsilon H)\right|_{\epsilon=0}\big]\)
both equal \(\left.\frac{d}{dt}F_\Lambda(H+tY)\right|_{t=0}\), where
\begin{equation}
F_\Lambda(H)\coloneqq
\int_0^\infty
\tr[(H-s\Lambda)_++(-H-s\Lambda)_+]\,ds.\label{eq:olc-potential}
\end{equation}
Recall that for invertible Hermitian \(X\),
\begin{equation}
\left.\frac{d}{dt}\tr[(X+tY)_+]\right|_{t=0}
=\tr[Y\{X>0\}].\label{eq:positive-part-derivative}
\end{equation}
Indeed, since \(X\) is invertible, for small \(t\) the positive
eigenvalues of \(X+tY\) are the perturbations of those of \(X\);
\(\tr[(X+tY)_+]\) is their sum, and its first-order change is the trace
of \(Y\) on their spectral subspace.

Write \(F_\Lambda(H+tY)=\int_0^\infty\varphi_s(t)\,ds\), where
\(\varphi_s(t)\coloneqq\tr[(H+tY-s\Lambda)_++(-H-tY-s\Lambda)_+]\).
By Eq.~\eqref{eq:positive-part-derivative}, for every \(s\) at which
\(\pm H-s\Lambda\) are invertible, which excludes only finitely many \(s\),
\begin{equation*}
\varphi_s'(0)=\tr[Y(\{H>s\Lambda\}-\{-H>s\Lambda\})];
\end{equation*}
the minus sign comes from perturbing \(-H\) by \(-tY\).
For \(|t|\le1\), the quotients \(t^{-1}(\varphi_s(t)-\varphi_s(0))\)
vanish for \(s>(\|H\|+\|Y\|)/\lambda_{\min}(\Lambda)\) and are bounded
by \(2\|Y\|_1\), since \(|\tr[A_+]-\tr[B_+]|\le\|A-B\|_1\).
The dominated convergence theorem therefore gives
\begin{equation}\label{eq:olc-from-potential}
\left.\frac{d}{dt}F_\Lambda(H+tY)\right|_{t=0}
=\int_0^\infty\tr[Y(\{H>s\Lambda\}-\{-H>s\Lambda\})]\,ds.
\end{equation}

To compute \(\left.\frac{d}{dt}F_\Lambda(H+tY)\right|_{t=0}\) a second way,
we evaluate \(F_\Lambda(H)\). Set \(\omega_r\coloneqq\Lambda_r^{-1/2}H\Lambda_r^{-1/2}\).
Proposition~\ref{prop-counting}, applied to \(\pm H\) at each threshold \(s>0\), gives
\begin{equation*}
\begin{aligned}
F_\Lambda(H)
&=\int_0^\infty s\int_0^\infty
\tr[\{\omega_r>sI\}+\{-\omega_r>sI\}]\,dr\,ds\\
\explain{Tonelli}&=\int_0^\infty\!\int_0^\infty
s\,\tr[\{\omega_r>sI\}+\{-\omega_r>sI\}]\,ds\,dr.
\end{aligned}
\end{equation*}
For \(s>0\), \(\{x>s\}+\{-x>s\}=\{|x|>s\}\), so
\(\int_0^\infty s\,(\{x>s\}+\{-x>s\})\,ds=\int_0^{|x|}s\,ds=x^2/2\).
Applying this to each eigenvalue of \(\omega_r\) gives
\begin{equation}
\begin{aligned}
F_\Lambda(H)
&=\frac12\int_0^\infty\tr[\omega_r^2]\,dr\\
\explain{cyclicity}&=\frac12\int_0^\infty
\tr[H\Lambda_r^{-1}H\Lambda_r^{-1}]\,dr.
\end{aligned}\label{eq:olc-quadratic}
\end{equation}

Replacing \(H\) by \(H+tY\) in Eq.~\eqref{eq:olc-quadratic} and using
\(\tr[H\Lambda_r^{-1}Y\Lambda_r^{-1}]=\tr[Y\Lambda_r^{-1}H\Lambda_r^{-1}]\)
(cyclicity) gives
\begin{equation*}
F_\Lambda(H+tY)=F_\Lambda(H)
+t\int_0^\infty\tr[Y\Lambda_r^{-1}H\Lambda_r^{-1}]\,dr
+\frac{t^2}{2}\int_0^\infty\tr[Y\Lambda_r^{-1}Y\Lambda_r^{-1}]\,dr,
\end{equation*}
where all integrals converge since
\(\|\Lambda_r^{-1}\|\le(\lambda_{\min}(\Lambda)+r)^{-1}\). Hence
\begin{equation}\label{eq:olc-from-quadratic}
\left.\frac{d}{dt}F_\Lambda(H+tY)\right|_{t=0}
=\int_0^\infty\tr[Y\Lambda_r^{-1}H\Lambda_r^{-1}]\,dr
=\tr\Big[Y\left.\frac{d}{d\epsilon}\log(\Lambda+\epsilon H)\right|_{\epsilon=0}\Big],
\end{equation}
where the last equality is Lieb's formula for the derivative of the
logarithm \cite{lie1973}.\footnote{Petz and T\'oth
\cite{pt1993} call this operator the Bogoliubov logarithmic
derivative of the family \(\Lambda+\epsilon H\) at \(\epsilon=0\).
If \(\Lambda+\epsilon H\) is a family of density operators, then
Eq.~\eqref{eq:olc-quadratic} identifies \(2F_\Lambda(H)\) with its
Bogoliubov--Kubo--Mori Fisher information.}
Since \(Y\) is arbitrary, Eqs.~\eqref{eq:olc-from-potential}
and~\eqref{eq:olc-from-quadratic} prove Eq.~\eqref{eq:olc}.
\end{proof}

\vspace{1cm}

\noindent\textbf{Acknowledgments.}
This research was supported by the Israel Science Foundation under Grant No.~1192/24.

\vspace{\baselineskip}
\noindent\textbf{Use of generative AI.}
We used generative AI to explore ideas and to help draft and edit the
manuscript. We take full responsibility for the content of the paper.

\bibliographystyle{apsrev4-2}
\bibliography{references}
\end{document}